\documentclass[aps, prd, twocolumn, superscriptaddress, floatfix, longbibliography, nofootinbib, bibnotes]{revtex4-2}

\pdfoutput=1
\usepackage{amsmath}
\usepackage{amssymb}
\usepackage{graphicx}
\usepackage{booktabs}
\usepackage{multirow}
\usepackage{array}
\newcolumntype{L}[1]{>{\raggedright\arraybackslash}p{#1}}
\usepackage{placeins}

\usepackage[colorlinks=true,breaklinks=true]{hyperref}
\usepackage[dvipsnames]{xcolor}
\definecolor{darkred}{rgb}{0.5,0,0}
\definecolor{darkblue}{rgb}{0,0,0.5}
\definecolor{firebrick}{rgb}{0.75,0.125,0.125}
\definecolor{darkgreen}{rgb}{0,0.5,0}
\hypersetup{urlcolor=darkblue,
	    citecolor=darkgreen,
	    linkcolor=firebrick}

\usepackage{orcidlink}

\graphicspath{{figures/}}

\newcommand{\ie}{{\it i.e.}}

\newcommand{\eq}{Eq.}

\newcommand{\fig}{Fig.}

\providecommand{\Ref}{}
\AtBeginDocument{\renewcommand{\Ref}{Ref.}}
\newcommand{\Refs}{Refs.}
\newcommand{\Tab}{Table}

\newcommand{\equ}[1]{\eq~(\ref{equ:#1})}
\newcommand{\figu}[1]{\fig~\ref{fig:#1}}
\newcommand{\tabl}[1]{\Tab~\ref{tab:#1}}
\newcommand{\dd}{\mathrm{d}}

\begin{document}
\title{Why neutrino intensity interferometry does not work}
\author{Mauricio Bustamante\,\orcidlink{0000-0001-6923-0865}}
\email{mbustamante@nbi.ku.dk}
\affiliation{Niels Bohr International Academy, Niels Bohr Institute,\\University of Copenhagen, 2100 Copenhagen, Denmark}

\date{December 14, 2026}

\begin{abstract}
Intensity interferometry infers the size of a source from pairs of emitted particles detected close to each other.  It is used with photons, to measure stellar radii, and in particle collisions, to measure the sizes of interaction regions.  With neutrinos, it has been proposed as a way to measure proto-neutron stars in supernovae, to locate anomalies in nuclear reactors, and to test whether neutrinos are Majorana fermions.  We show that neutrino intensity interferometry is not viable with any known source or detector.  Far too few pairs of detected neutrinos interfere, for two reasons.  First, neutrinos are fermions, so a source emits at most one into each quantum state.  Second, neutrinos interact weakly, so a detector records only a minuscule fraction of those that cross it.  As a result, each detected neutrino interferes, on average, with far fewer than one other detected neutrino, regardless of neutrino mass, wave-packet spreading, and oscillations.  A supernova 10~kpc away would yield about $10^{-13}$ pairs of neutrinos that interfere in Hyper-Kamiokande, $10^{17}$ times fewer than previously estimated.  The Sun, reactors, the atmosphere, and accelerators yield far fewer.  A viable measurement is unfeasible: it would require a detector with the mass of the Earth.
\end{abstract}
\maketitle
\section{Introduction}
\label{sec:introduction}
Can the size of a neutrino source be measured from pairs of detected neutrinos, as the size of a star is measured from pairs of detected photons?  Intensity interferometry (the Hanbury Brown--Twiss effect)~\cite{Brown:1956zza} infers the size of a source from how often two particles that it emits are detected close to each other.  The technique relies on the quantum statistics of identical particles~\cite{Purcell:1956}.  Bosons obey Bose--Einstein statistics and are detected close to each other more often than independent particles would be (bunching).  Fermions obey Fermi--Dirac statistics and are detected close to each other less often (antibunching), as experiments with electrons~\cite{Henny:1999, Oliver:1999, Kiesel:2002}, neutrons~\cite{Iannuzzi:2005dxj}, and atoms~\cite{Jeltes:2007} have confirmed.

With photons, intensity interferometry has measured the angular diameters of stars, first of Sirius~\cite{HanburyBrown:1956bqd} and later of others~\cite{HanburyBrown:1974, VERITAS:2024quv}.  In particle and nuclear collisions, it is the main tool of femtoscopy, \ie, the measurement of the size and lifetime of the femtometer-sized region from which the detected particles emerge~\cite{Goldhaber:1960sf, Baym:1997ce, Wiedemann:1999qn, Lisa:2005dd}.  With neutrinos, it has been proposed as a way to measure the radius of the proto-neutron star that forms in a core-collapse supernova~\cite{Wright:2017jwl, Wright:2018ihp}, to locate anomalies inside the core of a nuclear reactor~\cite{Vysotskii:2023}, and to test whether neutrinos are their own antiparticles, \ie, Majorana fermions~\cite{Gutierrez:2006bm}.

\begin{figure}[t]
  \centering
  \includegraphics[width=\columnwidth]{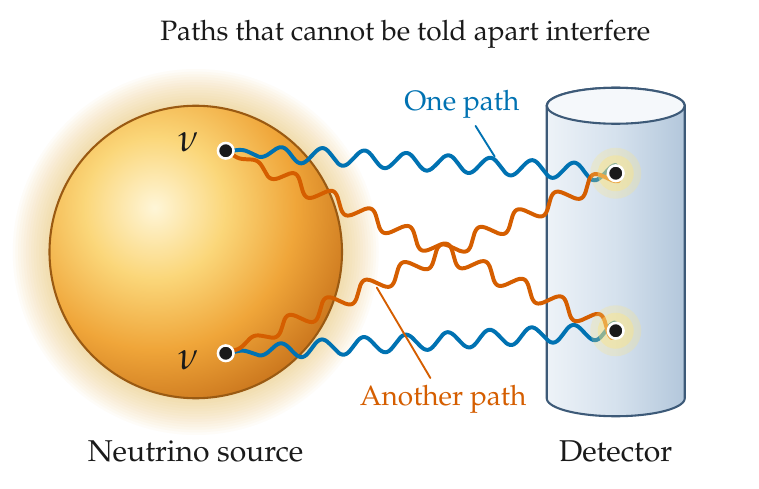}
  \caption{\textbf{\textit{Intensity interferometry with neutrinos.}}  Two identical neutrinos from a source are detected at two points.  The detector cannot tell which neutrino reached which point, so two paths end in the same pair of detections.  Because neutrinos are fermions, the two paths interfere destructively.  As a result, fewer pairs are detected closer to each other than a separation set by the angular size of the source.  We show that, for every known neutrino source, far fewer than one pair of detected neutrinos interferes.  See Sec.~\ref{sec:hbt} for details.}
  \label{fig:idea}
\end{figure}

\begin{figure*}[t]
  \centering
  \includegraphics[width=\textwidth]{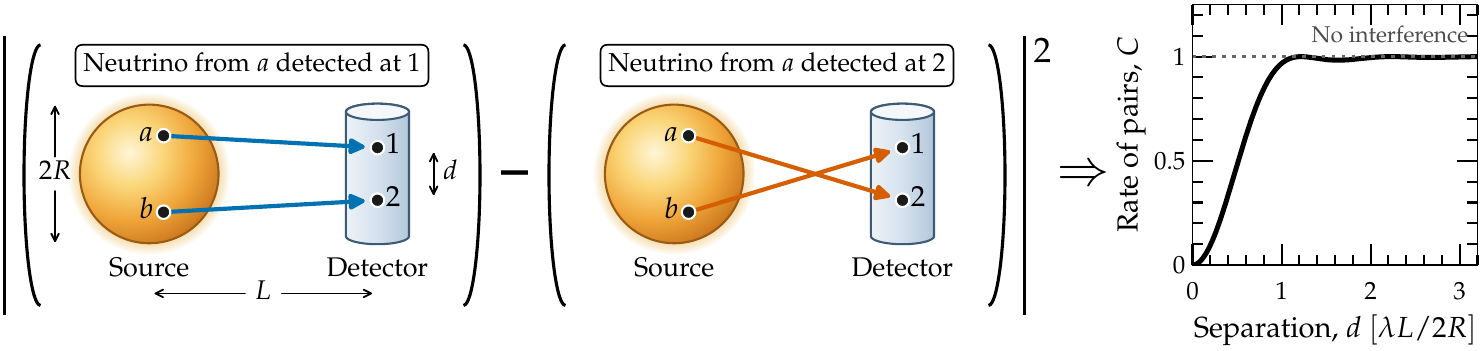}
  \caption{\textbf{\textit{Origin of the interference between two neutrinos.}}  Two neutrinos are emitted at points $a$ and $b$ of a source of radius $R$.  They are detected at points 1 and 2 of a detector a distance $L$ away.  The two detection points are a distance $d$ apart.  The amplitudes of the two paths that end in this pair of detections are subtracted, because neutrinos are fermions [\equ{amplitude}].  \textit{Right:} Resulting rate of pairs relative to the rate without interference, $C$ [\equ{correlation}], for a source that emits uniformly and for neutrinos of wavelength $\lambda$ that are detected at the same time.  See Sec.~\ref{sec:hbt} for details.}
  \label{fig:geometry}
\end{figure*}

Figure~\ref{fig:idea} shows the idea behind the technique.  Two neutrinos are emitted from different points of the source and are detected at two points of the detector.  Because the neutrinos are identical, the same pair of detections can arise in two ways, depending on which neutrino reaches which point.  We refer to these two ways as paths.  Since nothing distinguishes the two paths, they interfere, destructively in the case of fermions~\cite{Baym:1997ce}.  The resulting deficit of pairs appears only when the two detections are closer than a certain separation.  This separation is inversely proportional to the angular size of the source, so measuring it gives the angular size.

For the two paths to be indistinguishable, the two neutrinos must be detected close to each other in time, in energy, and in position.  The technique works only if the detector records pairs of neutrinos that are detected this close to each other.  The number of these pairs depends on two properties, one of the source and one of the detector.  The first is the number of particles that the source emits into each quantum state.  The second is the probability that a particle that crosses the detector is detected.  For starlight, the second property is favorable, since a photodetector records a sizable fraction of the photons that reach it.  For neutrinos, both properties are unfavorable.  Neutrinos are fermions, so at most one of them can occupy each quantum state.  In addition, they interact so weakly that even the largest detectors record only a minuscule fraction of the neutrinos that cross them.

In this paper, we calculate, among all the pairs of neutrinos that a detector records, how many interfere.  Our calculation applies to any source of neutrinos and to any detector that records them one by one.  We find that, for each detected neutrino, there are on average at most $f p$ other detected neutrinos that interfere with it.  Here, $f$ is the occupation number of the source, \ie, the mean number of neutrinos that it emits into each quantum state.  For fermions, $f$ cannot exceed one.  The detection probability, $p$, is the probability that a neutrino that crosses the detector is detected.  A similar result is known for starlight, where it determines the signal-to-noise ratio of intensity interferometry~\cite{HanburyBrown:1974}.  Our result holds regardless of the neutrino mass, of neutrino oscillations, and of the spreading of neutrino wave packets.

We apply our calculation to the three proposals above and to sources for which no use of the technique has been proposed: the Sun, the atmosphere, high-energy astrophysical sources, accelerators, and the cosmic neutrino background.  For a supernova 10~kpc away, the future Hyper-Kamiokande detector would record about $10^{-13}$ pairs of neutrinos that interfere, whereas earlier estimates for such a detector range from $10^4$~\cite{Wright:2017jwl} to $10^{-10}$~\cite{Li:2017efe}.  Pairs in which the two neutrinos are recorded by two detectors at different sites are far fewer.  Every other source yields fewer than $10^{-18}$ pairs.  \textbf{Neutrino intensity interferometry does not work with any known source, because too few of the detected pairs of neutrinos interfere, regardless of the precision of the detector.}  Observing the interference of neutrinos from a Galactic supernova would require a detector more than $10^{16}$ times more massive than Hyper-Kamiokande, \ie, a detector as massive as the Earth.

We introduce intensity interferometry in Sec.~\ref{sec:hbt}, compute the number of pairs of neutrinos that interfere in Sec.~\ref{sec:count}, and apply our result to each neutrino source in Sec.~\ref{sec:applications}.  In Sec.~\ref{sec:requirements}, we estimate the requirements for a viable measurement.  The appendices contain the derivations, the inputs that describe the supernova and the detectors, and the treatment of neutrino oscillations.
\section{Intensity interferometry in brief}
\label{sec:hbt}

\smallskip
\textit{Two neutrinos, two paths.}---Figure~\ref{fig:geometry} shows how the interference arises, according to the standard description of intensity interferometry~\cite{Glauber:1963fi, HanburyBrown:1974, Baym:1997ce, Alexander:2003ug}.  We consider a source of radius $R$ that is at a distance $L$ from a detector.  One neutrino is emitted at point $a$ of the source and another one at point $b$.  They are detected at points 1 and 2 of the detector, which are a distance $d$ apart.

Two paths lead to this pair of detections.  In the first path, the neutrino emitted at $a$ is detected at 1 and the neutrino emitted at $b$ is detected at 2.  In the second path, the two neutrinos are exchanged.  Because the neutrinos are identical, the probability of the pair of detections follows from the sum of the amplitudes of the two paths, not from the sum of their probabilities.  For fermions, exchanging the particles changes the sign of the amplitude, so the paths contribute with opposite signs.  The probability amplitude of the pair of detections is
\begin{equation}
 \label{equ:amplitude}
 \Psi(1,2) = \frac{1}{\sqrt{2}}\left[\psi_a(1)\,\psi_b(2) - \psi_a(2)\,\psi_b(1)\right] \;,
\end{equation}
where $\psi_a(1)$ is the amplitude for the neutrino emitted at $a$ to be detected at 1, and similarly for the other three amplitudes.  For bosons, like photons, the two terms are added instead of subtracted~\cite{Baym:1997ce}.

\smallskip
\textit{Measured quantity.}---A detector measures the rate at which pairs of neutrinos are detected at 1 and 2, $P(1,2)$.  Because the neutrinos are emitted independently, this rate is the sum of the probabilities $|\Psi(1,2)|^2$ of all the pairs of emission points, $a$ and $b$.  Likewise, the rate of single detections at 1 is $P(1) \equiv \sum_a |\psi_a(1)|^2$, and similarly for $P(2)$.  The correlation function compares the rate of pairs with the rates of single detections,
\begin{equation}
 \label{equ:correlation}
 C(1,2) \equiv \frac{P(1,2)}{P(1) P(2)} = \frac{\sum_{a,b} |\Psi(1,2)|^2}{P(1) P(2)} = 1 - |\gamma_{12}|^2 ,
\end{equation}
where $\gamma_{12} \equiv \sum_a \psi_a^*(1)\,\psi_a(2)/[P(1)\,P(2)]^{1/2}$, the degree of coherence, results from the interference between the paths (Sec.~\ref{sec:count_cell}).  When the two neutrinos are detected at the same time and place, $|\gamma_{12}| = 1$ and $C = 0$.  No such pairs are detected, as the Pauli exclusion principle requires of fermions.  When the two detections are far apart, $\gamma_{12} = 0$ and $C = 1$, as for independent detections.  The size of the source is inferred from the range in between, where $C$ rises from zero to one.

Figure~\ref{fig:geometry} also shows how $C$ grows with the separation between the detection points of two neutrinos of the same energy that are detected at the same time.  The deficit of pairs extends up to separations of about $\lambda L/(2R)$, where $\lambda$ is the neutrino wavelength.  The reason is that the phases of the two paths differ by about $2\pi r d/(\lambda L)$, where $r$ is the distance between the two emission points, measured across the line of sight.  The emission points are spread over the source, so $r$ takes values up to $2R$.  When $d$ is larger than about $\lambda L/(2R)$, the phase difference varies by more than a full cycle from one pair of emission points to another and the interference averages out.  Measuring the separation at which the deficit disappears gives the angular diameter of the source, $2R/L$.

\smallskip
\textit{Comparison with amplitude interferometry.}---In the more common amplitude interferometry, the light collected at two points is combined before it is detected, as in the stellar interferometer with which the diameter of a star was first measured~\cite{Michelson:1921}.  There, the interference appears in the rate of single detections, so every detected photon contributes.  Combining the two beams requires optics of extreme mechanical precision~\cite{HanburyBrown:1974}.  No equivalent exists for neutrinos, which cross matter almost freely.  Intensity interferometry requires only the times and positions of the detections, which is why it, and not amplitude interferometry, has been proposed for neutrinos.  Its cost is that only pairs of particles in the same quantum state contribute to the measurement.  In the theory of coherence~\cite{Glauber:1963fi}, amplitude interferometry measures the first-order correlation function of the field, whereas intensity interferometry measures the second-order one.  Flavor oscillations, the interference that has been observed with neutrinos, are an instance of amplitude interference, because they appear in the rate of single detections~\cite{Stodolsky:1998tc}.

\smallskip
\textit{The measurement on Sirius.}---Photons are bosons, so the photons from a star show bunching.  We use the first measurement of this effect on a star, Sirius~\cite{HanburyBrown:1956bqd}, to show what the technique requires.  Two photons from Sirius interfere only if they are detected within about $10^{-14}$~s of each other, but the detectors could not resolve time differences shorter than about $10^{-8}$~s~\cite{Baym:1997ce}.  As a result, only one in $10^6$ of the recorded pairs of photons interfered.

The measurement succeeded because the number of recorded pairs was enormous.  Sirius is the brightest star in the sky.  Its light was collected by two mirrors, each 1.56~m wide, and recorded by detectors that registered roughly 15\% of the photons that reached them~\cite{HanburyBrown:1974}.  A time resolution that is much coarser than the time within which two particles interfere does not prevent the measurement, as long as the detector records enough pairs.  We show next that neutrino detectors do not meet this condition for any known source.

\section{Interfering neutrino pairs}
\label{sec:count}

The conditions for two neutrinos to interfere (Sec.~\ref{sec:count_cell}) are standard results of the theory of coherence.  For supernova neutrinos, \Refs~\cite{Li:2016eba, Li:2017efe} expressed them via the overlap between neutrino wave packets and found too few pairs to observe the interference.  What is new here is twofold.  In Sec.~\ref{sec:count_pairs}, we compute the number of pairs from the occupation number of the source and the detection rate alone, for any source and detector.  In Sec.~\ref{sec:count_spreading}, we show that this number does not depend on the neutrino mass, or on the size or spreading of the neutrino wave packets.

\subsection{Conditions for two neutrinos to interfere}
\label{sec:count_cell}

Two detected neutrinos interfere only if the degree of coherence between their detections, $\gamma_{12}$ in \equ{correlation}, is close to one.  We compute the degree of coherence for a source that emits neutrinos independently of each other and at a rate that changes slowly (Appendix~\ref{app:derivation}).  For such a source,
\begin{equation}
 \label{equ:coherence}
 \gamma_{12} = \int \dd E\; s(E)\; e^{\,i[q(E)\Delta z - E\Delta t]/\hbar}\; \mu(E,\Delta\mathbf{x}_\perp) \;,
\end{equation}
where $s(E)$ is the energy spectrum of the detected neutrinos, normalized to one, $q(E)$ is the neutrino momentum, and $\mu$ accounts for the angular size of the source.  The two detections are separated by $\Delta t$ in time, by $\Delta z$ along the line of sight to the source, and by $\Delta\mathbf{x}_\perp$ across it.

Equation~(\ref{equ:coherence}) is the counterpart for neutrinos of two standard results for light~\cite{HanburyBrown:1974}.  Its dependence on time is the Fourier transform of the energy spectrum (the Wiener--Khinchin theorem~\cite{Wiener:1930, Khintchine:1934}).  Its dependence on position across the line of sight, $\mu$, is the Fourier transform of the distribution of the emission over the source (the van Cittert--Zernike theorem~\cite{vanCittert:1934, Zernike:1938}).  Two conditions for two neutrinos to interfere follow from \equ{coherence}.

First, the two neutrinos must be detected close to each other in time.  Equation~(\ref{equ:coherence}) adds waves of different energies.  Because they oscillate at different rates, they remain in phase only for a short time.  Beyond that time, their sum averages out and the interference disappears.  This time is the coherence time~\cite{HanburyBrown:1974},
\begin{equation}
 \label{equ:tauc}
 \tau_c \equiv \int \dd\Delta t\, |\gamma_{12}|^2 = h \int \dd E\, s(E)^2 \equiv \frac{h}{\Delta E_{\rm eff}} \;,
\end{equation}
where the last equality defines the effective width of the spectrum, $\Delta E_{\rm eff}$.  The wider the spectrum, the shorter the coherence time.  For the neutrinos from a supernova, whose spectrum is tens of MeV wide, the coherence time is about $10^{-22}$~s.  If the detector selects neutrinos within a narrower range of energies, $\delta E$, the coherence time grows to $h/\delta E$.  In general, two neutrinos interfere if the difference between their detection times, multiplied by the difference between their energies, is smaller than about $h$ (the time--energy uncertainty relation).  A separation along the line of sight is equivalent to a difference in time, since it delays one of the detections.

Second, the two neutrinos must be detected close to each other across the line of sight.  For a source that emits uniformly from a disk of radius $R$, at a distance $L$, we recover the result for a star of uniform brightness~\cite{HanburyBrown:1974},
\begin{equation}
 \label{equ:disc}
 \mu = \frac{2 J_1(u)}{u} \;,
\end{equation}
where $J_1$ is the Bessel function of the first kind of order one, $u = q R d/(\hbar L)$, and $d$ is the magnitude of $\Delta\mathbf{x}_\perp$.  For two neutrinos of the same energy that are detected at the same time, \equ{coherence} reduces to $\gamma_{12} = \mu$.  The correlation function, \equ{correlation}, is then $C = 1 - \mu^2$, which \figu{geometry} shows.

From \equ{disc}, the transverse coherence length is
\begin{equation}
 \label{equ:lc}
 \ell_c \equiv \frac{\lambda}{\theta_s} = \frac{\lambda L}{2R} \;,
\end{equation}
where $\lambda = h/q$ is the neutrino wavelength and $\theta_s \equiv 2R/L$ is the angular diameter of the source.  Two neutrinos interfere only if they are detected closer to each other than $\ell_c$, across the line of sight.  The larger the angular diameter of the source, the shorter the transverse coherence length.  It is hundreds of meters for a proto-neutron star 10~kpc away, but only a few nanometers or less for the Sun and for a nearby reactor.

Two neutrinos that meet both conditions cannot be told apart, so their two paths interfere.  Because neutrinos are fermions, the interference is destructive.  Such pairs are detected less often than pairs of independent neutrinos would be.  Two neutrinos in different quantum states do not meet both conditions and do not interfere.

\begin{figure}[t]
  \centering
  \includegraphics[width=\columnwidth]{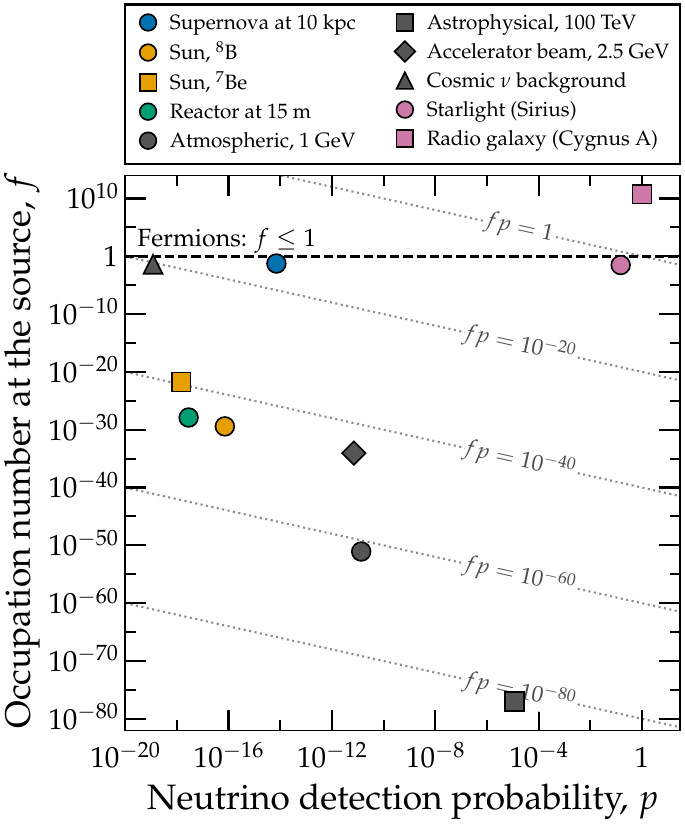}
  \caption{\textbf{\textit{Occupation number of a source and detection probability of a detector.}}  On average, a detected particle interferes with at most $f p$ other detected particles [\equ{bound}].  Each neutrino source is shown with a detector that observes it or would observe it: Hyper-Kamiokande for the supernova, Super-Kamiokande for the $^8$B solar and the atmospheric neutrinos, Borexino for the $^7$Be solar neutrinos, a 1-m$^3$ detector for the reactor, the near detector of DUNE for the accelerator beam, a 100-g tritium target for the cosmic neutrino background, and IceCube for the high-energy astrophysical neutrinos.  For the two sources of photons, $p$ is the probability of detecting a photon.  See Secs.~\ref{sec:count_pairs} and~\ref{sec:applications} for details.}
  \label{fig:occupation}
\end{figure}
\begin{figure*}[t]
  \centering
  \includegraphics[width=\textwidth]{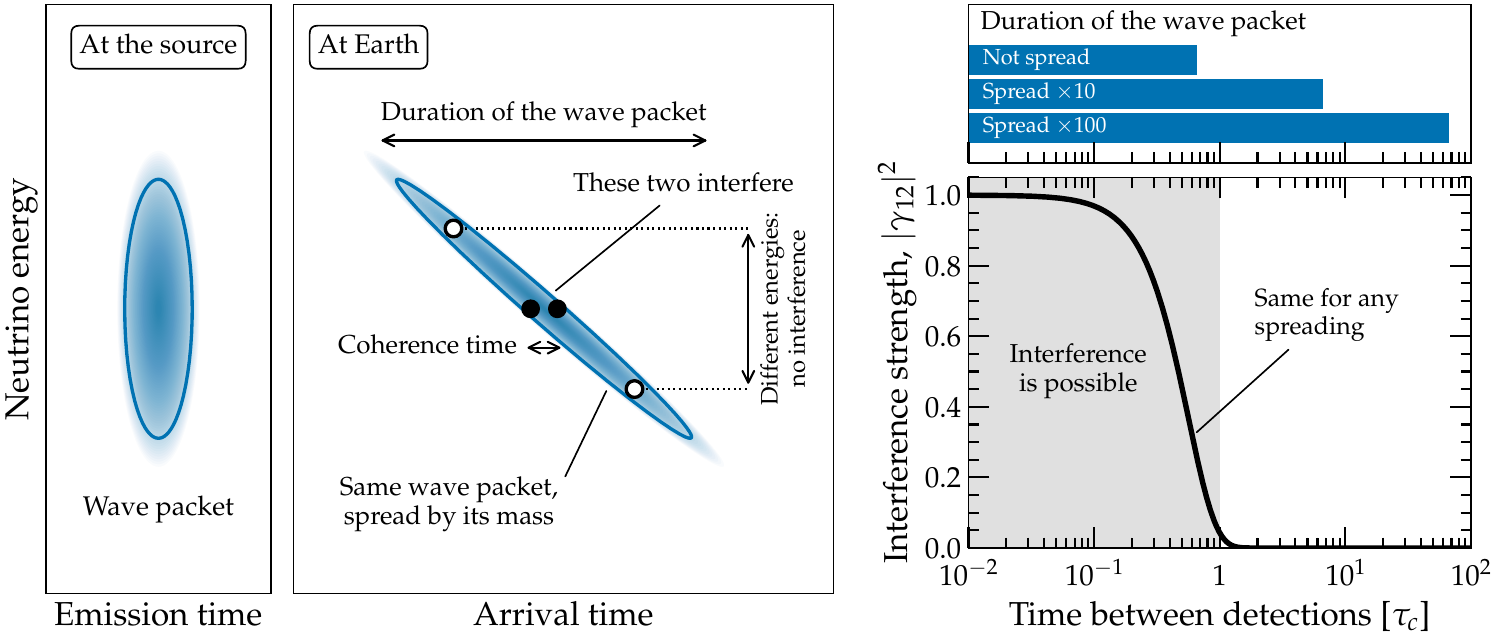}
  \caption{\textbf{\textit{Effect of the spreading of neutrino wave packets on the interference between two neutrinos.}}  \textit{Left:} Range of emission times and energies of one neutrino.  \textit{Center:} Range of arrival times and energies of the same neutrino at Earth, after its lower-energy components have been delayed because of the neutrino mass.  The arrival time then depends on the energy.  \textit{Right:} Strength of the interference between two neutrinos, $|\gamma_{12}|^2$ [\equ{coherence}], against the time between their detections, in units of the coherence time, $\tau_c$ [\equ{tauc}].  The duration of a wave packet is the full width at half maximum of its probability density.  The left and center panels are schematic.  See Sec.~\ref{sec:count_spreading} for details.}
  \label{fig:time_energy}
\end{figure*}

\subsection{Number of pairs}
\label{sec:count_pairs}

We compute the size of the deficit of pairs by counting, for each detected neutrino, how many other detected neutrinos would meet both conditions with it if the neutrinos were independent.  This number is the product of three factors.  The first factor is the occupation number, \ie, the mean number of neutrinos in each quantum state,
\begin{equation}
 \label{equ:occupation}
 f = \frac{\dd^4 N}{\dd A\,\dd t\,\dd E\,\dd\Omega}\, \frac{(hc)^3}{E^2 c} \;,
\end{equation}
where $\dd^4 N/(\dd A\,\dd t\,\dd E\,\dd\Omega)$ is the number of neutrinos of energy $E$ that cross a unit area per unit time, energy, and solid angle.  Because neutrinos are fermions, $f \leq 1$.

The second factor is the detection probability, $p = n \sigma \ell$.  Here, $n$ is the number of targets per unit volume in the detector, $\sigma$ is the cross section for a neutrino to interact with a target, and $\ell$ is the length of the detector that the neutrino crosses.  The third factor, $g \leq 1$, is the probability that a neutrino in that quantum state crosses the detector.  This probability is smaller than one only when the detector is narrower than the transverse coherence length (Appendix~\ref{app:derivation}).  On average, a detected neutrino interferes with $f\, p\, g$ other detected neutrinos.  Because neither $f$ nor $g$ can exceed one, this number of neutrinos is at most the detection probability,
\begin{equation}
 \label{equ:bound}
 f\, p\, g \;\leq\; p \;.
\end{equation}

Figure~\ref{fig:occupation} shows $f$ and $p$ for the neutrino sources that we consider and, for comparison, for two sources of photons.  Since $g \leq 1$, a detected particle interferes with at most $f p$ other detected particles.  For every neutrino source, this product is many orders of magnitude smaller than one.  The supernova and the cosmic neutrino background are the only neutrino sources whose occupation number, a few percent, is within a factor of 100 of the maximum allowed for fermions.  For the other neutrino sources, which are far more dilute, we find that the occupation number is tens of orders of magnitude smaller.  The detection probability is minuscule for all the neutrino sources that we consider, unlike for photons.

Figure~\ref{fig:occupation} also shows why intensity interferometry works with photons.  For starlight, the occupation number is similar to that of the supernova.  However, photodetectors record a sizable fraction of the photons, so $f p$ is about $10^{13}$ times larger.  At radio wavelengths, where there are many photons in each quantum state, $f p$ is far larger than one.  Neutrinos cannot compensate for their small detection probability with a large occupation number, because the Pauli exclusion principle limits their occupation number to one.  A small occupation number alone does not prevent the measurement.  The deficit of pairs has been observed in a beam of electrons whose occupation number was only about $10^{-4}$~\cite{Kiesel:2002}.  That measurement worked because electrons, unlike neutrinos, are detected with a sizable probability, and because the beam carried several billion electrons each second.  The antibunching of electrons was first observed in degenerate electron gases~\cite{Henny:1999, Oliver:1999}, because the best source of free electrons that was available at the time had an occupation number of only about $10^{-6}$~\cite{Oliver:1999}.

Adding $f\, p\, g$ over all the detected neutrinos gives the number of pairs of detected neutrinos that interfere,
\begin{equation}
 \label{equ:pairs}
 N_{\rm int} = \frac{h}{2} \int \dd t \int \dd E \left(\frac{\dd^2 N_{\rm det}}{\dd t\, \dd E}\right)^{2} \bar g(E,t) \;,
\end{equation}
where $\dd^2 N_{\rm det}/(\dd t\, \dd E)$ is the number of neutrinos detected per unit time and energy, and $\bar g$ is the average of $|\mu|^2$ over all the pairs of points in the detector.  The factor of $1/2$ counts each pair once.  The number of pairs that interfere, $N_{\rm int}$, is the size of the deficit of pairs that the technique would measure.  The quantity $h\, \dd^2 N_{\rm det}/(\dd t\, \dd E)$ is the mean number of neutrinos detected within a time $\delta t$ and a range of energies $\delta E$ such that $\delta t\, \delta E = h$.  For photons, the same quantity determines the signal-to-noise ratio of the intensity interferometry of starlight~\cite{HanburyBrown:1974}.  We use \equ{pairs} to compute all our results.  Appendix~\ref{app:derivation} derives \equ{pairs} and shows that its integrand is the product $f\, p\, g$ of \equ{bound}.

\begin{table*}[t]
  \caption{\textbf{\textit{Uses of neutrino intensity interferometry and number of pairs of neutrinos that interfere in each.}}  The coherence time [\equ{tauc}] and the transverse coherence length [\equ{lc}] are the largest separations, in time and in position, between two detected neutrinos that interfere.  For the supernova, the range covers stars of 11, 15, and 18 solar masses, $M_\odot$.  Its transverse coherence length is for a proto-neutron star of radius 20~km and neutrinos of 15~MeV.  The second row is for the 15-$M_\odot$ star.  Hyper-K and Super-K are Hyper-Kamiokande and Super-Kamiokande.  The last seven rows are sources without a proposed use.  For two detectors or two sources, the number of neutrinos detected is the total.  See Sec.~\ref{sec:applications} for details.}
  \label{tab:applications}
  \renewcommand{\arraystretch}{1.15}
  \begin{ruledtabular}
  \begin{tabular}{L{4.2cm}L{5.7cm}L{1.9cm}L{1.5cm}L{1.5cm}L{2.2cm}}
   Use or source & Source and detector & Neutrinos detected & Coherence time [s] & Transverse coherence length [m] & Pairs that interfere \\
   \hline
   Radius, proto-neutron star\footnotemark[1] & Supernova at 10~kpc, Hyper-K & \mbox{$(5$--$9) \times 10^{4}$} & $1 \times 10^{-22}$ & $6 \times 10^{2}$ & \mbox{$(0.4$--$2) \times 10^{-13}$} \\
   Same, with two detectors\footnotemark[2] & Same supernova, Hyper-K and Super-K & $7 \times 10^{4}$ & $1 \times 10^{-22}$ & $6 \times 10^{2}$ & $3 \times 10^{-19}$ \\
   Emission region, solar $^8$B $\nu$\footnotemark[2] & Sun, Super-K, 20~yr & $1 \times 10^{5}$ & $5 \times 10^{-22}$ & $2 \times 10^{-10}$ & $7 \times 10^{-43}$ \\
   Emission region, solar $^7$Be $\nu$\footnotemark[2] & Sun, Borexino, 10~yr & $1 \times 10^{5}$ & $1 \times 10^{-18}$ & $2 \times 10^{-9}$ & $5 \times 10^{-36}$ \\
   Anomalies in a reactor core\footnotemark[3] & Reactor, 1-m$^3$ detector at 15~m, $10^3$~s & 400 & $9 \times 10^{-22}$ & $1 \times 10^{-12}$ & $2 \times 10^{-43}$ \\
   Dirac or Majorana $\nu$\footnotemark[4] & Reactor and Sun, 1-kt detector, 10~yr & $5 \times 10^{3}$ & $9 \times 10^{-22}$ & --- & $< 2 \times 10^{-39}$ \\
   Atmospheric $\nu$\footnotemark[2] & Atmosphere, Super-K, 5326~days & $2 \times 10^{4}$ & $2 \times 10^{-24}$ & $3 \times 10^{-16}$ & $2 \times 10^{-57}$ \\
   TeV--PeV astro.\ $\nu$, source\footnotemark[2] & NGC~1068, IceCube, 3186~days & 79 & $1 \times 10^{-27}$ & --- & $< 1 \times 10^{-32}$ \\
   TeV--PeV astro.\ $\nu$, diffuse\footnotemark[2] & Whole sky, IceCube, 14~yr & $2 \times 10^{6}$ & $3 \times 10^{-27}$ & $4 \times 10^{-19}$ & $< 2 \times 10^{-66}$ \\
   Accel.\ $\nu$, $\pi$ decay in flight\footnotemark[2] & DUNE beam and near detector, 1~yr & $1 \times 10^{8}$ & $1 \times 10^{-24}$ & $7 \times 10^{-14}$ & $2 \times 10^{-38}$ \\
   Accel.\ $\nu$, $\pi$ decay at rest\footnotemark[2] & Spallation source, 14.6~kg at 19.3~m & 306 & $3 \times 10^{-18}$ & $2 \times 10^{-12}$ & $< 2 \times 10^{-38}$ \\
   Accelerator $\nu$, $\mu$ collider\footnotemark[2] & 10-TeV collider, detector at 5~km, 1~yr & $6 \times 10^{8}$ & $1 \times 10^{-27}$ & $1 \times 10^{-13}$ & $3 \times 10^{-37}$ \\
   Cosmic $\nu$ background\footnotemark[2] & Relic neutrinos, 100~g of tritium, 1~yr & 8 & $6 \times 10^{-10}$ & $7 \times 10^{-4}$ & $< 3 \times 10^{-19}$ \\
  \end{tabular}
  \end{ruledtabular}
  \footnotetext[1]{Proposed in \Ref~\cite{Wright:2017jwl}.}
  \footnotetext[2]{This work.}
  \footnotetext[3]{Proposed in \Ref~\cite{Vysotskii:2023}.}
  \footnotetext[4]{Proposed in \Ref~\cite{Gutierrez:2006bm}.}
\end{table*}

\subsection{Distance, neutrino mass, and wave-packet size}
\label{sec:count_spreading}

\smallskip
\textit{Distance.}---The occupation number is the same at the detector as at the source.  The flux of neutrinos falls with the square of the distance to the source, but so does the solid angle that the source subtends.  Their ratio, which enters \equ{occupation}, does not change.  Distance changes the number of pairs in two other ways.  A closer source yields more detected neutrinos, but it also has a shorter transverse coherence length (Sec.~\ref{sec:applications_supernova}).

\smallskip
\textit{Neutrino mass.}---Because neutrinos have mass, those of lower energy travel more slowly and arrive later.  For a supernova, this delay is far longer than the coherence time.  Nevertheless, it does not change the number of pairs of neutrinos that interfere.  Whether two neutrinos interfere depends on how close in time and in energy they are detected, not on when they were emitted.  The delay is the same for all the neutrinos of a given energy, so it shifts their detection times together.  This shift changes when the neutrinos of each energy are detected, but not how many are detected per unit time, which is what determines the number of pairs [\equ{pairs}].

\smallskip
\textit{Wave-packet size.}---Figure~\ref{fig:time_energy} shows why the size of the neutrino wave packets does not matter either.  Each neutrino is emitted as a wave packet that is short in time and, as a consequence, spans a range of energies.  On the way to Earth, its components of lower energy fall behind, so the wave packet lengthens.  For a supernova 10~kpc away, a neutrino mass of 0.1~eV, and a neutrino energy of 15~MeV, a wave packet that is 100~fm long when emitted is about 1~km long when it arrives, so it lasts a few microseconds~\cite{Wright:2017jwl}.

Two neutrinos do not interfere merely because their lengthened wave packets overlap.  Within a lengthened wave packet, the components of higher energy arrive earlier.  If two neutrinos whose wave packets overlap are detected far apart in time, their energies differ by an amount that distinguishes the two paths.  As a result, the two neutrinos do not interfere.

Figure~\ref{fig:time_energy} also shows that, however much the wave packets spread, two neutrinos interfere only if they are detected within the coherence time.  The strength of the interference, $|\gamma_{12}|^2$, falls with the time between the two detections in the same way for any amount of spreading.  Only the duration of the wave packets grows.  This result follows from \equ{coherence}, which depends on the energy spectrum of the detected neutrinos, but not on the size of their wave packets (Appendices~\ref{app:derivation} and~\ref{app:chirp}).  For this reason, the spreading does not change the number of pairs of neutrinos that interfere.  Likewise, neutrino oscillations depend on the energy spectrum of the neutrinos, but not on their wave-packet size~\cite{Kiers:1995zj, Stodolsky:1998tc}.  Reference~\cite{Stodolsky:1998tc} also remarked that neutrino beams are too dilute for correlations between the detections of two neutrinos to matter.

\section{Application to neutrino sources}
\label{sec:applications}
Table~\ref{tab:applications} lists the uses of neutrino intensity interferometry that we assess.  We also assess atmospheric, astrophysical, and accelerator neutrinos, and the cosmic neutrino background, for which no use has been proposed.  For each case, we apply \equ{pairs} to the neutrino source and to the detector involved.  In all cases, the number of pairs of neutrinos that interfere is many orders of magnitude smaller than one.  The reason differs from one source to another.  For a supernova and for the cosmic neutrino background, the occupation number is a few percent, so the number of pairs is limited by the detection probability.  For the other sources, both the occupation number and the detection probability are minuscule.  In addition, for most of them, the transverse coherence length is far smaller than any detector, so two neutrinos interfere only if they are detected nanometers apart, or closer.

\subsection{Radius of a proto-neutron star}
\label{sec:applications_supernova}

In a core-collapse supernova, neutrinos are emitted during several seconds from the surface of the proto-neutron star~\cite{Mirizzi:2015eza}.  Intensity interferometry would measure its radius.  Reference~\cite{Wright:2017jwl} estimated that Hyper-Kamiokande would detect enough pairs of neutrinos that interfere to make the measurement possible.  Later, \Ref~\cite{Wright:2018ihp} concluded that the measurement is unfeasible, because it would require a time resolution of $10^{-21}$~s.  We consider the electron antineutrinos, $\bar{\nu}_e$, which, in water and in liquid scintillator, are detected mainly via inverse beta decay, $\bar{\nu}_e + p \to e^+ + n$~\cite{Mirizzi:2015eza, Strumia:2003zx}.  We take their emission from simulations of the collapse of stars of 11, 15, and 18 solar masses, $M_\odot$~\cite{Wang:2022dva, SNEWS:2021ewj} (Appendix~\ref{app:inputs}).

\begin{figure}[t]
  \centering
  \includegraphics[width=\columnwidth]{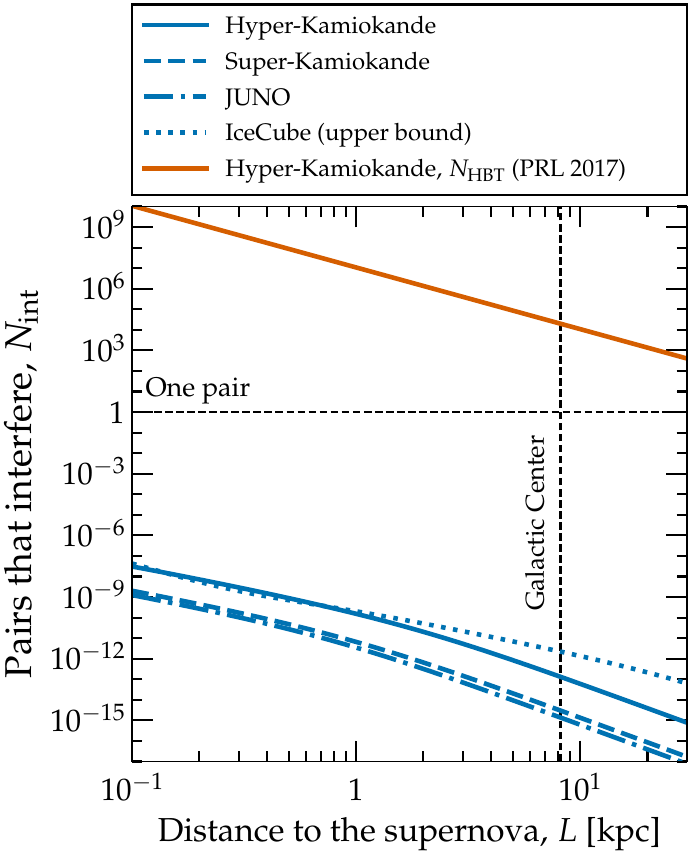}
  \caption{\textbf{\textit{Number of pairs of supernova neutrinos that interfere.}}  We compute this number with \equ{pairs} for the $\bar{\nu}_e$ from the collapse of a 15-$M_\odot$ star, detected via inverse beta decay.  For IceCube, which does not detect individual neutrinos, this number is an upper bound.  No detector would record even one such pair.  For comparison, $N_{\rm HBT}$ is the number of pairs estimated by \Ref~\cite{Wright:2017jwl} [\equ{published}], which scales with distance as $L^{-3}$.  See Sec.~\ref{sec:applications_supernova} for details.}
  \label{fig:supernova_distance}
\end{figure}

Figure~\ref{fig:supernova_distance} shows how the number of pairs of neutrinos that interfere changes with the distance to the supernova, $L$, in four detectors: Hyper-Kamiokande~\cite{Hyper-Kamiokande:2018ofw, Hyper-Kamiokande:2021frf}, Super-Kamiokande~\cite{Super-Kamiokande:2016yck}, JUNO~\cite{JUNO:2015zny}, and IceCube~\cite{IceCube:2011cwc}.  For a supernova 10~kpc away, as assumed in \Ref~\cite{Wright:2017jwl}, far fewer than one pair of neutrinos would interfere in Hyper-Kamiokande, whatever the mass of the star (\tabl{applications}).  A closer supernova would yield more pairs that interfere, but still far fewer than one in any detector.

Two effects determine how the number of pairs that interfere changes with the distance.  First, the number of detected neutrinos is proportional to $L^{-2}$, so the number of pairs of detected neutrinos is proportional to $L^{-4}$.  Second, the transverse coherence length, $\ell_c$ [\equ{lc}], is proportional to $L$.  At 10~kpc, it is 10 times larger than Hyper-Kamiokande, so any two neutrinos are detected close enough in position to interfere.  For a supernova closer than about 1~kpc, however, the transverse coherence length is smaller than the detector.  Then, two neutrinos interfere only if they are detected within $\ell_c$ of each other.  The fraction of such pairs is proportional to $L^2$, so the number of pairs that interfere grows only as $L^{-2}$.  Even for a supernova as close as 0.2~kpc, an extreme case that we choose as an illustration, we find fewer than $10^{-8}$ pairs of neutrinos that interfere.

IceCube would detect more neutrinos than Hyper-Kamiokande.  However, it would record only the combined increase in the rate of its photomultipliers, not each neutrino separately~\cite{IceCube:2011cwc}.  Our calculation counts the pairs among all the neutrinos that IceCube detects, as if it recorded each of them.  Because it does not, it would identify fewer pairs than we count, so our result for IceCube is only an upper bound.

Changes of flavor inside the star alter the energy spectrum of the detected $\bar{\nu}_e$, which changes the number of pairs by a factor of 2--2.5 at most (Appendix~\ref{app:flavor}).

Figure~\ref{fig:supernova_distance} also shows the estimate of \Ref~\cite{Wright:2017jwl}, $N_{\rm HBT}$.  In that estimate, two neutrinos interfere if they are detected within a time $\tau_{\rm wp}$ of each other, where $\tau_{\rm wp}$ is the duration of a neutrino wave packet when it arrives at Earth, lengthened by spreading.  For $N_{\rm det}$ neutrinos detected during a time $T$, the number of such pairs is
\begin{equation}
 \label{equ:published}
 N_{\rm HBT} = \frac{N_{\rm det}^2\, \tau_{\rm wp}}{T} \;.
\end{equation}
For the values used in \Ref~\cite{Wright:2017jwl}, $\tau_{\rm wp} = 9$~$\mu$s, $N_{\rm det} = 1.1 \times 10^5$, and $T = 10$~s, this estimate yields $10^4$ pairs.  Our equivalent result, $N_{\rm int}$, is $10^{17}$ times smaller.

\begin{figure*}[t]
  \centering
  \includegraphics[width=\textwidth]{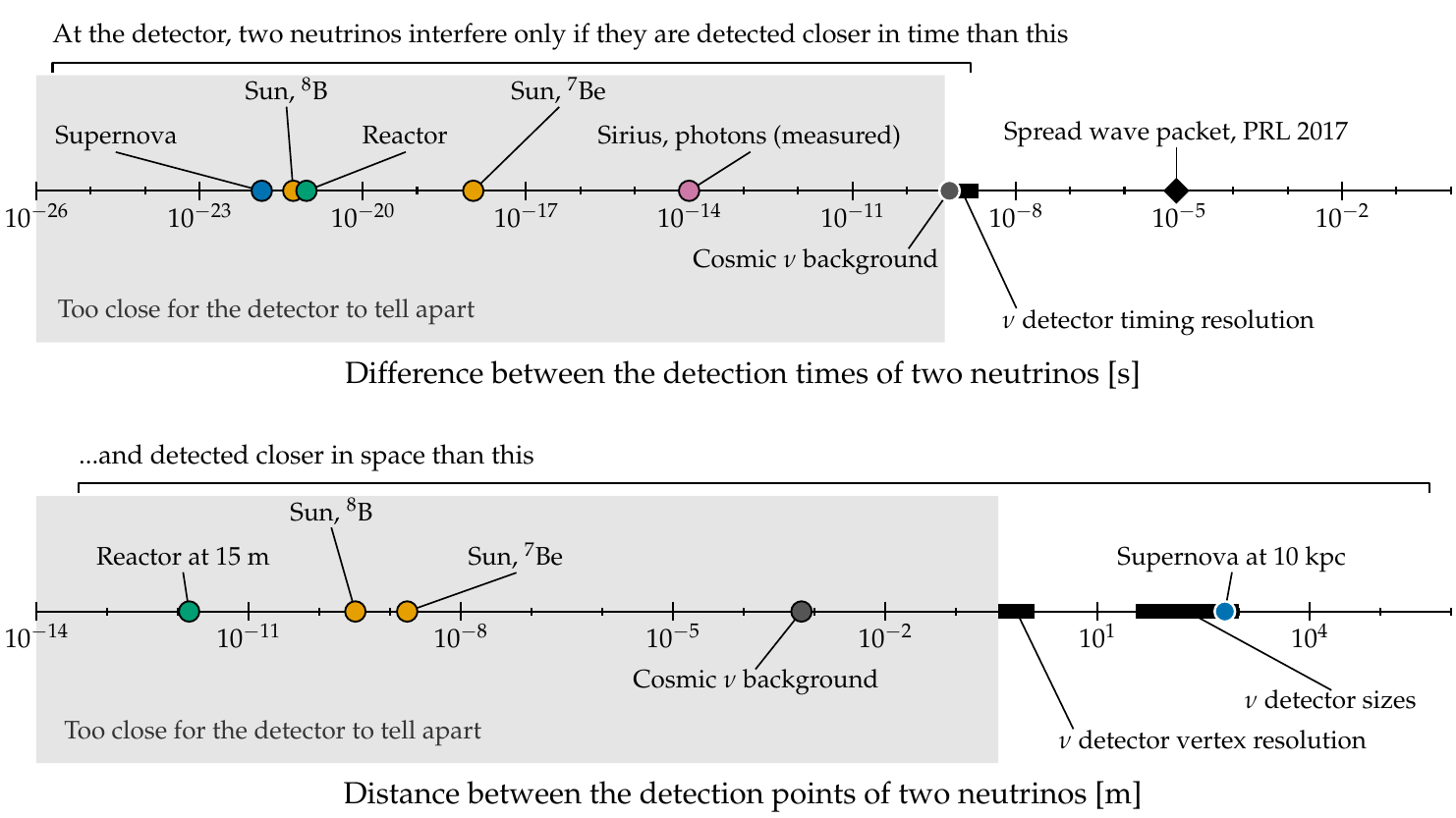}
  \caption{\textbf{\textit{How close to each other two neutrinos must be detected to interfere.}}  \textit{Top:} Coherence time of each source [\equ{tauc}], compared to the time resolution of neutrino detectors.  \textit{Bottom:} Transverse coherence length of each source [\equ{lc}], compared to the position resolution and the size of neutrino detectors.  The resolutions are those of Super-Kamiokande.  The sizes range from that of JUNO to that of IceCube.  A coarse resolution lowers the signal-to-noise ratio [\equ{snr}], but not the number of pairs of neutrinos that interfere.  A detector that is larger than the transverse coherence length does lower the number of pairs that interfere.  See Secs.~\ref{sec:applications_supernova}, \ref{sec:applications_sun}, and~\ref{sec:applications_relic} for details.}
  \label{fig:scales}
\end{figure*}

The two results differ in the time within which two neutrinos interfere.  To compare them, we evaluate \equ{pairs} for a constant detection rate and a flat energy spectrum, which gives $N_{\rm int} = N_{\rm det}^2 \tau_c/(2T)$.  This expression has the same form as \equ{published}, but it contains the coherence time, $\tau_c$, in place of the duration of the wave packet, $\tau_{\rm wp}$.  The coherence time is $7 \times 10^{16}$ times shorter.  The overlap between two lengthened wave packets does not, by itself, make their neutrinos interfere (Sec.~\ref{sec:count_spreading}).

Figure~\ref{fig:scales} shows how close to each other two neutrinos must be detected to interfere, in time and in position, for the supernova, the Sun, a reactor, and the cosmic neutrino background.  For the other sources in \tabl{applications}, the separations are similar or smaller.  For every source except the cosmic neutrino background, the coherence time is many orders of magnitude shorter than the time that detectors can resolve.  Only the lengthened wave packets of \equ{published} last longer than that time.  However, a coherence time that is too short to resolve is not what prevents the measurement.  In the measurement on Sirius (Sec.~\ref{sec:hbt}), the coherence time was also far shorter than the time resolution.  That measurement succeeded because it recorded many pairs.  Conversely, the coherence time of the cosmic neutrino background is comparable to the time resolution of detectors, but too few of its neutrinos would be detected (Sec.~\ref{sec:applications_relic}).

If a detector resolves time to within $\delta t$ and energy to within $\delta E$, the pairs that interfere are a small part of all the pairs that are detected within $\delta t$ and $\delta E$ of each other.  The deficit must be found against the statistical fluctuations in their number.  As we show in Appendix~\ref{app:derivation}, the resulting signal-to-noise ratio is
\begin{equation}
 \label{equ:snr}
 \mathrm{SNR} = \left(N_{\rm int}\, \frac{h}{4\,\delta t\,\delta E}\right)^{1/2} \;.
\end{equation}
We adopt $\delta t = 1$~ns and $\delta E = 2$~MeV, which are typical of Super-Kamiokande~\cite{Super-Kamiokande:2016yck}.  For Hyper-Kamiokande, $\mathrm{SNR} \approx 10^{-13}$.  The finest resolution that the time--energy uncertainty relation allows is $4\,\delta t\,\delta E = h$.  With it, $\mathrm{SNR}$ would be $\sqrt{N_{\rm int}}$, which is still only about $3 \times 10^{-7}$.

Measuring the radius of a proto-neutron star with neutrino intensity interferometry is not viable.  A supernova in our Galaxy yields far fewer than one pair of detected neutrinos that interfere.  A better time or energy resolution would not change this number~\cite{Li:2016eba, Li:2017efe}.

\subsection{Emission region of solar neutrinos}
\label{sec:applications_sun}

Solar neutrinos are produced by nuclear fusion in the core of the Sun, within about 0.1 solar radii of its center~\cite{Herrera:2023}.  Intensity interferometry would, in principle, measure the size of this region.  We consider two kinds of solar neutrinos: the $^8$B neutrinos in Super-Kamiokande~\cite{Super-Kamiokande:2016yck} and the $^7$Be neutrinos in Borexino~\cite{Bellini:2011rx}.  The $^8$B neutrinos have a continuous energy spectrum that reaches 16~MeV~\cite{Bahcall:1996qv}, whereas the $^7$Be neutrinos have a narrow line at 0.86~MeV~\cite{Bahcall:1994cf}.

Figure~\ref{fig:scales} also shows that the Sun has a far shorter transverse coherence length than the supernova.  For a supernova 10~kpc away, the transverse coherence length is larger than every detector that we consider except IceCube.  In contrast, because the Sun is nearby, the region that emits its neutrinos has a far larger angular diameter (about $10^{-3}$~rad, against $10^{-16}$~rad for the proto-neutron star).  Solar neutrinos then have a transverse coherence length [\equ{lc}] of 2~nm or less (\tabl{applications}).  Two solar neutrinos interfere only if they are detected this close to each other across the line of sight.  In a detector that is tens of meters wide, almost no pair of detected neutrinos is that close.  This lowers the number of pairs that interfere by a factor of $10^{19}$ for $^7$Be and of $10^{22}$ for $^8$B neutrinos.

We use the rates at which Super-Kamiokande has detected $^8$B neutrinos~\cite{Super-Kamiokande:2016yck} and Borexino has detected $^7$Be neutrinos~\cite{Bellini:2011rx}, and consider 20 and 10~years of data, respectively.  Table~\ref{tab:applications} shows that, for the $^8$B neutrinos, the number of pairs that interfere is negligible.  The line of the $^7$Be neutrinos is only a few keV wide~\cite{Bahcall:1994cf}, so their coherence time is 2000 times longer than that of the $^8$B neutrinos.  The longer coherence time and the smaller reduction due to position, $10^{19}$ against $10^{22}$, raise the number of pairs that interfere by a factor of nearly $10^7$ relative to the $^8$B neutrinos.  The resulting number remains many orders of magnitude below one.

Measuring the size of the region that emits solar neutrinos with intensity interferometry is not viable.  The Sun emits far fewer neutrinos into each quantum state than a supernova does.  In addition, because the Sun is nearby, two of its neutrinos interfere only if they are detected within nanometers of each other.  Practically no two neutrinos are detected this close.

\subsection{Nuclear reactors}
\label{sec:applications_reactors}

A nuclear reactor is a compact source of $\bar{\nu}_e$ that can be observed from a short distance.  Reference~\cite{Vysotskii:2023} proposed to locate regions of anomalous power inside the core of a reactor from the correlations between the neutrinos detected by nearby detectors.  Its example is a 1-m$^3$ detector placed 15~m from the core, which would detect 0.4 neutrinos per second.  According to its estimate, this detector would locate such a region to within 1~m in $10^3$~s.  On this basis, \Ref~\cite{Vysotskii:2023} deemed the method suitable to monitor reactors in normal operation.

We compute the number of pairs of neutrinos that interfere in this case, using the energy spectrum of the antineutrinos from the fission of $^{235}$U~\cite{Huber:2011wv} and a core of radius 1.6~m~\cite{DANSS:2018fnn}.  For the neutrinos detected in $10^3$~s, this number is negligible (\tabl{applications}).

The estimate of \Ref~\cite{Vysotskii:2023} differs from ours in two ways.  First, it considers two neutrinos to be correlated if they are detected within $10^{-8}$~s of each other.  This time is the duration of the pulse that the detector produces for each neutrino.  It is $10^{13}$ times longer than the coherence time.  Second, it bases the precision of the measurement on the number of detected neutrinos, not on the number of pairs.  In $10^3$~s, the detector would record only $2 \times 10^{-6}$ pairs of neutrinos detected within $10^{-8}$~s of each other.

Locating anomalies inside a reactor core with neutrino intensity interferometry is not viable.  The detector records too few neutrinos for any two of them to be detected within the coherence time of each other.  Because the reactor is so close, the two neutrinos would also have to be detected within 1~pm of each other.

\subsection{Dirac or Majorana neutrinos}
\label{sec:applications_majorana}

If neutrinos are Majorana fermions, a neutrino and an antineutrino are the same particle with opposite helicity.  Reference~\cite{Gutierrez:2006bm} proposed a thought experiment with two point sources: a reactor, which emits antineutrinos, and a ``small sun,'' which emits neutrinos.  If neutrinos are Majorana fermions, a neutrino from one source and an antineutrino from the other could interfere.  Their interference would be suppressed by $m^2/E^2$, where $m$ is the neutrino mass and $E$ is the neutrino energy.  If neutrinos are Dirac fermions, they could not interfere.  This is how, in principle, intensity interferometry could reveal whether neutrinos are Dirac or Majorana fermions.  Reference~\cite{Gutierrez:2006bm} judged the measurement to be prohibitive, because neutrinos are detected at too low a rate and with too coarse an energy resolution.  It did not estimate how many pairs of neutrinos would interfere.

We evaluate this thought experiment with the Sun and a nearby reactor as the two sources.  We consider pairs made up of one reactor antineutrino and one solar neutrino, and compute how many of them are detected within the coherence time of each other.  We take a 1-kton detector that operates for 10~years (our choices) and detects one reactor antineutrino per day, the rate that \Ref~\cite{Gutierrez:2006bm} quotes for existing detectors.  We find $5 \times 10^{-24}$ such pairs, before requiring that the two neutrinos also be detected close to each other in position.  The suppression is $4 \times 10^{-16}$ for $m = 0.1$~eV and $E = 5$~MeV, so a negligible number of pairs would interfere (\tabl{applications}).

Testing whether neutrinos are Dirac or Majorana fermions with intensity interferometry is not viable, as \Ref~\cite{Gutierrez:2006bm} anticipated.  The reason is that the suppression by $m^2/E^2$ applies to a number of pairs of detected neutrinos that is already negligible.

\subsection{Several detectors}
\label{sec:applications_detectors}

The first intensity interferometers correlated the light detected by two separate telescopes~\cite{HanburyBrown:1956bqd}.  The equivalent for neutrinos is to look for pairs in which each neutrino is detected by a different detector.  This is useful only if the two detectors are closer to each other than the transverse coherence length.  For the Sun and for reactors, that length is nanometers or less, so we consider only a supernova.  The two closest large detectors, Hyper-Kamiokande and Super-Kamiokande, are 8~km apart~\cite{Hyper-Kamiokande:2021frf}.  This is more than 10 times the transverse coherence length of a supernova 10~kpc away.  For these two detectors, we find $10^5$ times fewer pairs of neutrinos that interfere than inside Hyper-Kamiokande alone.

All other large detectors are thousands of kilometers from each other.  Combining any two of them yields at most $10^{-26}$ pairs of neutrinos that interfere.  The transverse coherence length grows in proportion to the distance to the supernova.  However, the number of neutrinos that each detector records falls with the square of that distance, so the number of pairs that interfere is even smaller for a more distant supernova.

For a supernova, using several detectors does not make neutrino intensity interferometry viable.  Detectors at different sites are much farther apart than the transverse coherence length, so each one contributes only the pairs that interfere inside it.  Super-Kamiokande and JUNO~\cite{JUNO:2015zny} together add only 3\% to the pairs that interfere inside Hyper-Kamiokande.

\subsection{Atmospheric neutrinos}
\label{sec:applications_atmospheric}

No use of intensity interferometry has been proposed for atmospheric neutrinos.  We assess them because they are the most abundant natural neutrinos at GeV energies and because detectors such as Super-Kamiokande have recorded tens of thousands of them.

We compute the number of pairs of muon neutrinos, $\nu_\mu$, that interfere in Super-Kamiokande during 5326~days~\cite{Super-Kamiokande:2017yvm}.  In that time, Super-Kamiokande detected about $4 \times 10^4$ atmospheric neutrinos of all flavors.  We use the atmospheric $\nu_\mu$ flux of \Ref~\cite{Honda:2015fha} and a cross section that grows linearly with energy~\cite{Formaggio:2012cpf}.  These neutrinos have a short coherence time, since their energies span a few GeV.  They arrive from the whole sky ($4\pi$~sr), so their transverse coherence length is a fraction of their wavelength, which is $10^{-15}$~m at 1~GeV.  Because both are so small, the number of pairs of atmospheric neutrinos that interfere is negligible (\tabl{applications}).

Intensity interferometry of atmospheric neutrinos is not viable.  The measurement would also have no purpose, because the size of the atmosphere is known.

\subsection{High-energy astrophysical neutrinos}
\label{sec:applications_astrophysical}

IceCube detects neutrinos with energies of TeV to PeV that come from astrophysical sources~\cite{IceCube:2013low, Ackermann:2022rqc}.  No use of intensity interferometry has been proposed for them.  One conceivable use is to measure the size of the region that emits the neutrinos in a source.

A candidate source is the active galaxy NGC~1068.  IceCube attributes 79 neutrinos to it in 3186~days, mainly with energies between 1.5 and 15~TeV~\cite{IceCube:2022der}.  The size of the region that emits them is unknown.  Even if this region were so small that all of IceCube, which is about 1~km across~\cite{IceCube:2011cwc}, lay within one transverse coherence length, only $10^{-32}$ pairs would interfere.  On average, IceCube detects one of these neutrinos every 40~days, whereas two of them interfere only if they are detected within about $10^{-27}$~s of each other, which is their coherence time.

Most astrophysical neutrinos are not associated with a source and arrive from the whole sky.  IceCube records them in two kinds of samples.  The first contains 60 events with energies above 60~TeV, recorded in 7.5~years, most of them due to astrophysical neutrinos~\cite{IceCube:2020wum}.  The second contains $1.6 \times 10^6$ muon tracks, recorded in 14~years, but it includes atmospheric neutrinos and atmospheric muons~\cite{IceCube:2026ifi}.  We use the second sample and treat all of its events as identical neutrinos, which overestimates the number of pairs.  As for the atmospheric neutrinos of Sec.~\ref{sec:applications_atmospheric}, the transverse coherence length is a fraction of the wavelength.  The number of pairs of these neutrinos that interfere is negligible (\tabl{applications}).

Intensity interferometry of high-energy astrophysical neutrinos is not viable.  Detectors record far too few of them for any two to interfere.

\subsection{Accelerator neutrinos}
\label{sec:applications_accelerator}

Accelerators produce the most intense beams of neutrinos.  Their neutrinos arrive in short pulses, so they are detected closer to each other in time than the neutrinos of a steady source.  No use of intensity interferometry has been proposed for them.  We quantify, for three kinds of accelerator sources, the remark that neutrino beams are too dilute for two detections to be correlated~\cite{Stodolsky:1998tc}.

\smallskip

\textit{Pions that decay in flight.}---Most neutrino beams come from pions that decay as they travel along a pipe.  The most intense one will be the beam of DUNE~\cite{DUNE:2021tad}.  Its near detector, 574~m from the target, will record $10^8$ $\nu_\mu$ per year, in beam spills that last 10~$\mu$s each.  We approximate their energy spectrum by a Gaussian that is centered at 2.5~GeV, where the flux peaks~\cite{DUNE:2021tad}, and is 1~GeV wide.  Before any condition on position, only $3 \times 10^{-11}$ pairs per year would be close enough in time and in energy to interfere.  We take the source to be as wide as the pipe, which is 2~m in radius~\cite{DUNE:2021tad}.  The transverse coherence length is far smaller than the detector, which is several meters wide.  This lowers the number of pairs that interfere by a further factor of about $10^{27}$ (\tabl{applications}).

\smallskip

\textit{Pions that decay at rest.}---At a spallation source, pions stop inside the target before they decay.  Each one emits a $\nu_\mu$ whose energy, 29.8~MeV, is fixed by the masses of the pion and of the muon~\cite{COHERENT:2021yvp}.  These neutrinos form a narrow line, as the solar $^7$Be neutrinos do.  We estimate its width to be about 1~keV, from the thermal motion of the pions.  The coherence time is far longer than for a neutrino beam (\tabl{applications}).  However, few of these neutrinos are detected.  At the Spallation Neutron Source~\cite{COHERENT:2021yvp}, a 14.6-kg detector 19.3~m from the target recorded 306 neutrinos, in pulses 378~ns long~\cite{COHERENT:2021xmm}.  The target is about 50~cm long and close to the detector, so the transverse coherence length is far smaller than the detector.  Even if all 306 neutrinos belonged to the line, the number of pairs of neutrinos that interfere would be negligible.

\smallskip

\textit{Muon collider.}---The muons that circulate in a muon collider decay into neutrinos.  The resulting neutrino beams would be far more intense and better collimated than those from pions.  We consider a collider with a center-of-mass energy of 10~TeV~\cite{Accettura:2023ked} and the detector proposed in \Ref~\cite{Choi:2026yzw}, placed 5~km from the point where the two muon beams collide.  This detector would record about $10^9$ neutrinos per year, in pulses that last 5~ps.  We count only the $\nu_\mu$ from one of the two beams, because only identical neutrinos interfere.  In one year, only $4 \times 10^{-11}$ pairs would be close enough in time and in energy to interfere, wherever in the detector the two neutrinos are detected.  The muon beam is about 1~cm wide~\cite{Choi:2026yzw}, so the transverse coherence length is far smaller than the detector, which is 2.6~m wide.  This lowers the number of pairs of neutrinos that interfere by a further factor of about $10^{26}$ (\tabl{applications}).

\smallskip

Intensity interferometry is not viable with accelerator neutrinos, from existing or proposed facilities.  In every case, the neutrinos reach the detector spread over an area that is many orders of magnitude larger than the area within which two of them interfere.

\subsection{Cosmic neutrino background}
\label{sec:applications_relic}

The neutrinos left over from the early Universe have not been detected yet.  We assess them because, like the neutrinos from a supernova, they have a large occupation number.  They follow a Fermi--Dirac distribution with a temperature of 1.95~K~\cite{Long:2014zva}.  At their mean momentum, their occupation number is a few percent.  Because their momenta are tiny, their wavelength is about 2~mm.  For a neutrino mass of 0.05~eV (our choice), their energies differ from one another by only a few $\mu$eV, which makes their coherence time the longest in \tabl{applications}.

However, very few of them would be detected.  Capture on 100~g of tritium~\cite{Weinberg:1962zza}, the target proposed by PTOLEMY~\cite{PTOLEMY:2019hkd}, would yield 8 neutrinos per year if neutrinos are Majorana fermions and 4 if they are Dirac fermions~\cite{Long:2014zva}.  To maximize the number of pairs, we take the tritium to be packed into a sphere 9~cm across (our choice, which corresponds to a density of 0.3~g~cm$^{-3}$).  Even then, the number of pairs that interfere would be far smaller than one per year (\tabl{applications}).

Intensity interferometry of the cosmic neutrino background is not viable.  This case shows that a large occupation number is not enough.  The probability of detecting each neutrino must be large, too.

\section{Requirements for a viable measurement}
\label{sec:requirements}

Section~\ref{sec:applications} shows that existing and planned detectors would record far fewer than one pair of neutrinos that interfere.  Here, we estimate how many such pairs a measurement requires and what detector would record them.  We find that these requirements cannot be met.

\smallskip
\textit{Number of pairs required.}---According to \equ{snr}, detecting the deficit of pairs with $\mathrm{SNR} = 1$ requires $N_{\rm int} \approx 4\,\delta t\,\delta E/h$ pairs of neutrinos that interfere.  For the resolution that we adopt in Sec.~\ref{sec:applications_supernova}, 1~ns and 2~MeV, this amounts to $2 \times 10^{12}$ pairs.  This is $10^{25}$ times more than Hyper-Kamiokande would record from a supernova in our Galaxy.  A better resolution lowers the number of pairs required, but not enough.  Even with the finest resolution that the time--energy uncertainty relation allows, a detector would need to record at least one pair, whereas Hyper-Kamiokande would record $10^{-13}$.  A closer supernova is not enough either.  From 0.2~kpc away, Hyper-Kamiokande would record fewer than $10^{-8}$ pairs of neutrinos that interfere (Sec.~\ref{sec:applications_supernova}).

\smallskip
\textit{Detector required.}---For a given source, the number of pairs that interfere increases only if the detector records more neutrinos.  As an illustration, we consider a detector with the mass of the Earth.  We assume that every nucleon in it is a target, with a cross section of $10^{-41}$~cm$^2$, and that every interaction is recorded.

From a supernova 10~kpc away, a detector as massive as the Earth would record $8 \times 10^{21}$ neutrinos.  Because this detector is far larger than the transverse coherence length, only a fraction of $5 \times 10^{-9}$ of the pairs of detected neutrinos are close enough to each other to interfere.  We assume that the detector locates each neutrino to within the transverse coherence length, so that it can select these pairs (Appendix~\ref{app:derivation}).  We then find $4 \times 10^{12}$ pairs that interfere and $\mathrm{SNR} = 1.5$.  A viable measurement would require a detector as massive as the Earth, which is $3 \times 10^{16}$ times more massive than Hyper-Kamiokande.

\smallskip
\textit{Comparison with photons.}---The measurement of stellar radii succeeded with an occupation number no larger than that of supernova neutrinos (\figu{occupation}).  It succeeded because photons are detected with a sizable probability, so it recorded an enormous number of them.  In addition, photons are bosons, so their occupation number is not limited to one.  Neutrinos have neither advantage, since their occupation number is at most one and their detection probability is minuscule.

\smallskip
\textit{Feasibility.}---The requirements for a viable measurement are not achievable.  Neither a better resolution nor a closer source provides the number of pairs required.  Only a detector as massive as the Earth provides it.  The limitation is not technological.  It exists because neutrinos are fermions and because they interact weakly.  No detector can change either property.

\section{Summary}
\label{sec:summary}

Intensity interferometry infers the size of a source from how often two particles that it emits are detected close to each other.  Compared with independent particles, quantum statistics makes such pairs more frequent for bosons and less frequent for fermions, like neutrinos.  The technique has measured the sizes of stars, using photons, and of the regions from which the detected particles emerge in particle collisions.  With neutrinos, it has been proposed as a way to measure the size of the proto-neutron star formed in a supernova, to locate regions of anomalous power inside a reactor core, and to test whether neutrinos are their own antiparticles.  We have assessed these proposals with a single criterion, the number of pairs of detected neutrinos that interfere, and applied it also to solar, atmospheric, high-energy astrophysical, and accelerator neutrinos, and to the cosmic neutrino background.

We have shown that each detected neutrino interferes, on average, with at most $f p$ other detected neutrinos.  Here, $f$ is the occupation number, \ie, the number of neutrinos in each quantum state at the source, and $p$ is the fraction of the neutrinos crossing the detector that are detected.  Because neutrinos are fermions, $f \leq 1$.  In addition, $p$ is minuscule, because neutrinos interact weakly: $10^{-14}$ for a Galactic supernova neutrino in Hyper-Kamiokande.  For a given rate and energy spectrum of the detected neutrinos, the number of pairs that interfere does not depend on the neutrino mass, on the spreading of neutrino wave packets, on neutrino oscillations, or on the resolution of the detector.

\textbf{In every case that we have considered, far fewer than one pair of detected neutrinos would interfere.}  A supernova 10~kpc away yields about $10^{-13}$ pairs in Hyper-Kamiokande, $10^{17}$ times fewer than the number estimated before~\cite{Wright:2017jwl}.  The Sun, nuclear reactors, the atmosphere, and accelerators yield $10^{-35}$ pairs or fewer.  For them, $f$ is many orders of magnitude smaller than for a supernova.  Their sources also span such large angles that two of their neutrinos interfere only when they are detected within a few nanometers of each other, or closer.  High-energy astrophysical neutrinos yield fewer than $10^{-32}$ pairs, because so few of them are detected.  The cosmic neutrino background has a large occupation number, but far too few of its neutrinos would be detected.  Detectors at different sites are too far apart from each other for their neutrinos to interfere.

Our conclusion does not depend on numerical simulations.  \textbf{The limitation is fundamental: because neutrinos are fermions and interact weakly, each detected neutrino interferes with far fewer than one other, for any source and any detector.}  Only the specific numbers of pairs that we quote depend on simulations, on models, and on measured or projected detection rates.  These inputs capture what matters for intensity interferometry: how many neutrinos are detected, when, and with what energies, and how large their source is.  The number of pairs differs by a factor of a few among the supernova simulations that we use.  Our approximations for the other sources change it by a few orders of magnitude at most, which does not alter the conclusion.

A viable measurement would require a detector with the mass of the Earth.  Neutrinos are valuable messengers because they interact weakly: they reach us from far away and through opaque matter.  The same property rules out their intensity interferometry.

\begin{acknowledgments}
MB is supported by {\sc Villum Fonden} under project no.~29388.  In this work, the author used Claude for research assistance in code development, numerical auditing, figure preparation, and editorial revision.  All scientific judgments, validation decisions, and responsibility for the manuscript remain with the author.
\end{acknowledgments}
\appendix
\section{Derivation of the pair rate}
\label{app:derivation}

Here, we derive Eqs.~(\ref{equ:correlation}), (\ref{equ:coherence}), (\ref{equ:pairs}), and (\ref{equ:snr}) of the main text.  We also relate \equ{pairs} to \equ{bound}.

\subsection{Correlation function}
\label{app:derivation_correlation}

We describe the neutrinos of one species with a field operator, $\hat{\psi}(x)$, where $x \equiv (t, \mathbf{x})$ is the time and position of a detection.  The rate of single detections at $x$ is proportional to $G(x,x)$~\cite{Glauber:1963fi}, where
\begin{equation}
 \label{equ:twopoint}
 G(x_1, x_2) \equiv \langle \hat{\psi}^\dagger(x_1)\, \hat{\psi}(x_2) \rangle
\end{equation}
is the two-point function of the neutrinos emitted by the source.  The rate of pairs of detections at $x_1$ and $x_2$ is proportional to $\langle \hat{\psi}^\dagger(x_1)\, \hat{\psi}^\dagger(x_2)\, \hat{\psi}(x_2)\, \hat{\psi}(x_1) \rangle$.  The source emits the neutrinos independently of each other.  They do not interact on their way to the detector.  For such fermions~\cite{Baym:1997ce}, this quantity is
\begin{equation}
 \label{equ:wick}
 \begin{aligned}
  & \langle \hat{\psi}^\dagger(x_1)\, \hat{\psi}^\dagger(x_2)\, \hat{\psi}(x_2)\, \hat{\psi}(x_1) \rangle \\
  & \qquad = G(x_1,x_1)\, G(x_2,x_2) - |G(x_1,x_2)|^2 \;.
 \end{aligned}
\end{equation}
Dividing \equ{wick} by the product of the rates of single detections gives \equ{correlation}, with the degree of coherence
\begin{equation}
 \label{equ:gamma_def}
 \gamma_{12} = \frac{G(x_1,x_2)}{\left[ G(x_1,x_1)\, G(x_2,x_2) \right]^{1/2}} \;.
\end{equation}

\subsection{Degree of coherence}
\label{app:derivation_coherence}

Each neutrino is emitted as a wave packet, $\phi_a(x)$, at a time $t_a$ and from a point of the source.  This wave packet is the amplitude $\psi_a$ of Sec.~\ref{sec:hbt}.  Because the neutrinos are emitted independently of each other, the two-point function is the sum over all of them,
\begin{equation}
 \label{equ:packets}
 G(x_1, x_2) = \sum_a \phi_a^\ast(x_1)\, \phi_a(x_2) \;.
\end{equation}
We write each wave packet as a superposition of plane waves of different energies, $E$,
\begin{equation}
 \label{equ:planewaves}
 \phi_a(x) = \int \dd E\; c_a(E)\; e^{\,i[q(E)\, L_a(\mathbf{x}) - E\,(t - t_a)]/\hbar} \;,
\end{equation}
where $c_a(E)$ is the amplitude of the plane wave of energy $E$ and $L_a(\mathbf{x})$ is the distance from the emission point to $\mathbf{x}$.  In \equ{packets}, the product of a plane wave of energy $E$ in $\phi_a^\ast(x_1)$ and one of energy $E^\prime$ in $\phi_a(x_2)$ contains the phase $e^{-i(E-E^\prime) t_a/\hbar}$.  The sum over the neutrinos includes a sum over their emission times.  If the source emits $\dot{N}$ neutrinos per unit time, and this rate changes little during the time $\hbar/|E-E^\prime|$, the sum over the emission times is
\begin{equation}
 \label{equ:diagonal}
 \dot{N} \int \dd t_a\; e^{-i(E-E^\prime)\, t_a/\hbar} = h\, \dot{N}\, \delta(E - E^\prime) \;.
\end{equation}
Only the products of two plane waves of the same energy remain.  The two-point function becomes
\begin{equation}
 \label{equ:twopoint_energy}
 G(x_1, x_2) \propto \sum_a \int \dd E\, |c_a(E)|^2\, e^{i(q\, \Delta L_a - E\, \Delta t)/\hbar} \;,
\end{equation}
where $q \equiv q(E)$, $\Delta L_a \equiv L_a(\mathbf{x}_2) - L_a(\mathbf{x}_1)$, $\Delta t \equiv t_2 - t_1$, and the sum now runs over the emission points.

Equation~(\ref{equ:twopoint_energy}) has two consequences.  First, it contains only the difference between the distances from the emission point to the two detection points, $\Delta L_a$.  The phase that a plane wave acquires over the rest of its path is the same in $\phi_a^\ast(x_1)$ and in $\phi_a(x_2)$, so it cancels.  For this reason, the distance to the source and the neutrino mass enter only through the separation between the two detections.  Second, each wave packet enters only through $|c_a(E)|^2$, which, added over the wave packets, is the energy spectrum of the neutrinos.  The duration of a wave packet depends also on the relative phases of its plane waves, which cancel in the same way.  Hence, wave packets of any duration yield the same two-point function, provided that their energy spectrum is the same.

For a distant source, $\Delta L_a = \Delta z + \boldsymbol{\theta}_a \cdot \Delta\mathbf{x}_\perp$, where $\boldsymbol{\theta}_a$ is the small angle between the direction of travel of the neutrino and the line of sight.  The sum over the emission points then gives the following factor:
\begin{equation}
 \label{equ:mu_general}
 \mu(E, \Delta\mathbf{x}_\perp)
 =
 \frac{\int \dd^2\theta\; I(\boldsymbol{\theta}, E)\; e^{\,i q(E)\, \boldsymbol{\theta} \cdot \Delta\mathbf{x}_\perp/\hbar}}
      {\int \dd^2\theta\; I(\boldsymbol{\theta}, E)} \;,
\end{equation}
where $I(\boldsymbol{\theta}, E)$ is the number of neutrinos of energy $E$ that arrive from the direction $\boldsymbol{\theta}$.  This result is the van Cittert--Zernike theorem~\cite{vanCittert:1934, Zernike:1938}.  Inserting \equ{twopoint_energy} into \equ{gamma_def} yields \equ{coherence}.  In it, each energy is weighted by the probability of detecting a neutrino of that energy, so that $s(E)$ is the energy spectrum of the detected neutrinos.  For a source that emits uniformly from a disk, \equ{mu_general} becomes \equ{disc}~\cite{HanburyBrown:1974}.

\subsection{Number of pairs that interfere}
\label{app:derivation_pairs}

We denote by $\dot{N}_{\rm det}(t)$ the rate at which the detector records neutrinos.  Without interference, the number of pairs of detected neutrinos would be $\frac{1}{2} \int \dd t_1 \int \dd t_2\, \dot{N}_{\rm det}(t_1)\, \dot{N}_{\rm det}(t_2)$, where the factor of $1/2$ counts each pair once.  According to \equ{correlation}, the interference reduces this number of pairs by
\begin{equation}
 \label{equ:pairs_time}
 N_{\rm int} = \frac{1}{2} \int \dd t_1 \int \dd t_2\; \dot{N}_{\rm det}(t_1)\, \dot{N}_{\rm det}(t_2)\, |\gamma_{12}|^2 \;.
\end{equation}
The degree of coherence differs from zero only if the two detection times are within about the coherence time of each other.  The detection rate, $\dot{N}_{\rm det}(t)$, changes little during such a short time, so we set $\dot{N}_{\rm det}(t_2) = \dot{N}_{\rm det}(t_1)$ and integrate $|\gamma_{12}|^2$ over the difference between the two times, $\Delta t$.  Equation~(\ref{equ:coherence}) is the Fourier transform, in $\Delta t$, of $s(E)\, \mu\, e^{\,i q(E) \Delta z/\hbar}$.  By Parseval's theorem,
\begin{equation}
 \label{equ:parseval}
 \int \dd\Delta t\; |\gamma_{12}|^2 = h \int \dd E\; s(E)^2\, |\mu(E, \Delta\mathbf{x}_\perp)|^2 \;,
\end{equation}
which, for $\mu = 1$, is the coherence time, \equ{tauc}.  We then use $\dd^2 N_{\rm det}/(\dd t\, \dd E) = \dot{N}_{\rm det}\, s(E)$ and average $|\mu|^2$ over the positions of the two detections inside the detector, which gives $\bar{g}$.  The result of these steps is \equ{pairs}.

\subsection{Relation between Eqs.~(\ref{equ:bound}) and (\ref{equ:pairs})}
\label{app:derivation_equivalence}

According to \equ{pairs}, a detected neutrino of energy $E$ interferes, on average, with $h\, [\dd^2 N_{\rm det}/(\dd t\, \dd E)]\, \bar{g}$ other detected neutrinos.  We show that this number equals $f p g$.  Since $(hc)^3/(E^2 c) = h \lambda^2$, where $\lambda$ is the neutrino wavelength, the occupation number in \equ{occupation} is
\begin{equation}
 \label{equ:occupation_flux}
 f = \frac{h\, \lambda^2\, \Phi_E}{\Omega} \;,
\end{equation}
where $\Phi_E$ is the number of neutrinos that cross a unit area per unit time and energy, and $\Omega$ is the solid angle that the source subtends.  A detector of volume $V$ records neutrinos at a rate $\dd^2 N_{\rm det}/(\dd t\, \dd E) = \Phi_E\, \sigma\, n\, V$.

We first consider a detector that is narrower than the transverse coherence length.  In this case, $\bar{g} = 1$.  The volume of the detector is $V = A \ell$, where $A$ is its area across the line of sight.  Then,
\begin{equation}
 \label{equ:equivalence}
 h\, \frac{\dd^2 N_{\rm det}}{\dd t\, \dd E}\, \bar{g} = f\, (n \sigma \ell)\, \frac{A}{A_c} \;,
\end{equation}
where $A_c \equiv \lambda^2/\Omega$ is the area, across the line of sight, within which two detected neutrinos interfere.  This is the product $f\, p\, g$ of \equ{bound}, with the detection probability $p = n \sigma \ell$ and with $g = A/A_c$.  We next consider a detector of uniform thickness, $\ell$, that is wider than the transverse coherence length.  In this case, $\bar{g} = A_c/A$.  Equation~(\ref{equ:equivalence}) then holds with $g = 1$, as stated in Sec.~\ref{sec:count_pairs}.  In both cases, $h\, [\dd^2 N_{\rm det}/(\dd t\, \dd E)]\, \bar{g} = f\, p\, g$.  Hence, \equ{pairs} is the sum of $f\, p\, g$ over the detected neutrinos, with the factor of $1/2$ that counts each pair once.

\subsection{Signal-to-noise ratio}
\label{app:derivation_snr}

A detector that resolves time to within $\delta t$ and energy to within $\delta E$ cannot tell which pairs of neutrinos interfere.  It can only count the pairs that are detected within $\delta t$ and $\delta E$ of each other.  If the transverse coherence length is larger than the detector, the number of these pairs without interference would be
\begin{equation}
 \label{equ:pairs_all}
 N_{\rm all} = \frac{1}{2}\, (2\, \delta t)\, (2\, \delta E) \int \dd t \int \dd E \left( \frac{\dd^2 N_{\rm det}}{\dd t\, \dd E} \right)^{2} \;.
\end{equation}
Here, the factor of $1/2$ counts each pair once, as in \equ{pairs}.  The factors $2\, \delta t$ and $2\, \delta E$ are the ranges of time and of energy, around one neutrino of a pair, within which the other one is detected.  Comparing with \equ{pairs} for $\bar{g} = 1$ gives $N_{\rm all} = (4\, \delta t\, \delta E/h)\, N_{\rm int}$.  The interference lowers $N_{\rm all}$ by $N_{\rm int}$.  This deficit must be distinguished from the statistical fluctuations of $N_{\rm all}$, whose size is $\sqrt{N_{\rm all}}$.  The ratio of the deficit to these fluctuations, $N_{\rm int}/\sqrt{N_{\rm all}}$, is the signal-to-noise ratio of \equ{snr}.

If the detector is larger than the transverse coherence length, \equ{snr} holds up to a factor of order one under two conditions.  First, the detector must locate each neutrino to better than the transverse coherence length.  Second, only the pairs detected within that length of each other must be counted.  Otherwise, $\mathrm{SNR}$ is smaller.

\section{Spreading of wave packets}
\label{app:chirp}

Here, we show why the spreading of the neutrino wave packets does not lengthen the time within which two detected neutrinos interfere (Sec.~\ref{sec:count_spreading}).  We also describe how we compute the quantities shown in \figu{time_energy}.

\subsection{Wave packets at the detector}
\label{app:chirp_packets}

For $m c^2 \ll E$, a neutrino of energy $E$ and mass $m$ travels a distance $L$ from its source in a time
\begin{equation}
 \label{equ:arrival_time}
 t(E) \approx \frac{L}{c} \left( 1 + \frac{m^2 c^4}{2 E^2} \right) \;.
\end{equation}
A wave packet contains a range of energies, of width $\sigma_E$.  Its components of lower energy arrive later.  The wave packet arrives with a duration
\begin{equation}
 \label{equ:duration}
 \sigma_t = \frac{L}{c}\, \frac{m^2 c^4}{E^3}\, \sigma_E \;.
\end{equation}
For the values used in \Ref~\cite{Wright:2017jwl}, $L = 10$~kpc, $m = 0.1$~eV, $E = 15$~MeV, and a wave packet that is 100~fm long when emitted, for which $\sigma_E = 1$~MeV, the duration is 3~$\mu$s.  Reference~\cite{Wright:2017jwl} takes 3 times this duration, 9~$\mu$s, as the time within which two detected neutrinos interfere.

Inside the lengthened wave packet, each arrival time corresponds to one energy.  According to \equ{arrival_time}, the energy that arrives changes with time at the rate
\begin{equation}
 \label{equ:chirp}
 \frac{\dd E}{\dd t} = - \frac{c}{L}\, \frac{E^3}{m^2 c^4} \;.
\end{equation}

\subsection{Sum over wave packets}
\label{app:chirp_sum}

The wave packets that overlap at the detector at a given time were emitted at different times.  Because of \equ{chirp}, each of them arrives with a different energy at that time.  Together, these energies cover the energy width of a wave packet, $\sigma_E$.  In the two-point function, \equ{packets}, each wave packet contributes a wave that oscillates with the time between the two detections, $\Delta t$, at the energy with which the wave packet arrives.  These waves remain in phase with each other only while $\Delta t$ is shorter than about $\hbar/\sigma_E$.  For longer values of $\Delta t$, the sum of all these waves cancels.

Consequently, two neutrinos interfere only if they are detected within about $\hbar/\sigma_E$ of each other, regardless of the length of their wave packets.  This time depends only on the range of energies of the neutrinos, as does the coherence time [\equ{tauc}].  It does not depend on the neutrino mass or on the distance to the source.

\subsection{Quantities shown in Fig.~\ref{fig:time_energy}}
\label{app:chirp_test}

Figure~\ref{fig:time_energy} shows the strength of the interference for Gaussian wave packets of energy width $\sigma_E$ that are emitted at a constant rate.  For them, \equ{coherence} gives $|\gamma_{12}|^2 = \exp[-(\sigma_E \Delta t/\hbar)^2]$ for two neutrinos detected at the same position.  Its integral over $\Delta t$ is the coherence time, $\sqrt{\pi}\, \hbar/\sigma_E$, for any amount of spreading.  We define the duration of a wave packet as the full width at half maximum of its probability density.  For a wave packet that is not spread, the duration is $\sqrt{2 \ln 2}\, \hbar/\sigma_E$, \ie, 0.66 times the coherence time.  Figure~\ref{fig:time_energy} also shows this duration lengthened by factors of 10 and 100.

\section{Supernova model, cross sections, detectors}
\label{app:inputs}

\subsection{Supernova model}
\label{app:inputs_supernova}

The supernova simulations that we use (Sec.~\ref{sec:applications_supernova}) are two-dimensional~\cite{Wang:2022dva, SNEWS:2021ewj}.  For each of the three stars, they provide the number of $\bar{\nu}_e$ emitted per unit time and energy.  Depending on the star, they end between 3.6 and 4.8~s after the collapse.  During this time, the star emits between $4.6 \times 10^{52}$ and $8.5 \times 10^{52}$~erg in $\bar{\nu}_e$.

The radius of the proto-neutron star enters our calculation via the transverse coherence length and the occupation number.  We take this radius from a simulation of the collapse of a star of 18.6~$M_\odot$~\cite{MPA:Bollig2016}, as the radius at which the density of matter is $10^{11}$~g~cm$^{-3}$ (our choice).  It shrinks from 66~km at 0.05~s after the collapse to 23~km at 1~s and to 15~km at 4~s.  For a supernova 10~kpc away, the transverse coherence length that results is much larger than Hyper-Kamiokande.  In that case, taking the radius into account lowers the number of pairs that interfere by only 5\%.

\subsection{Cross sections}
\label{app:inputs_cross_sections}

Supernova and reactor antineutrinos are detected via inverse beta decay.  We use the cross section from \Ref~\cite{Strumia:2003zx}, which is $1.6 \times 10^{-41}$~cm$^2$ at 15~MeV.  Neglecting the recoil of the neutron, the positron receives the antineutrino energy minus 1.3~MeV, the difference between the masses of the neutron and of the proton~\cite{Strumia:2003zx}.

Solar neutrinos are detected via their elastic scattering on electrons.  For the $^8$B neutrinos in Super-Kamiokande, we compute the rate of scattered electrons with kinetic energy above 3.49~MeV and scale it to the measured rate, 19 per day~\cite{Super-Kamiokande:2016yck}.  For the $^7$Be neutrinos in Borexino, we use the measured rate, 46 per day in 100~tons of scintillator~\cite{Bellini:2011rx}, and the shape of the $^7$Be line from \Ref~\cite{Bahcall:1994cf}.

\subsection{Detectors}
\label{app:inputs_detectors}

For supernova neutrinos, we consider four detectors.  Hyper-Kamiokande contains 217~kt of water in its inner detector~\cite{Hyper-Kamiokande:2021frf}, a cylinder about 65~m in diameter and in height.  Super-Kamiokande contains 32~kt of water in its inner detector~\cite{Super-Kamiokande:2016yck}.  JUNO contains 20~kt of liquid scintillator, with $1.4 \times 10^{33}$ free protons, in a sphere 35.4~m in diameter~\cite{JUNO:2015zny}.  In these three detectors, we count the positrons with energy above 5~MeV in water and above 1~MeV in scintillator (our choices), and assume that each of them is detected.  IceCube has 5160 optical modules, each sensitive to positrons within 580~m$^3$ of ice~\cite{IceCube:2011cwc}.

For solar neutrinos, the detector masses are the fiducial masses of the measurements above: 22.5~kt in Super-Kamiokande~\cite{Super-Kamiokande:2016yck} and 76~tons in Borexino~\cite{Bellini:2011rx}.  For reactor neutrinos, the detector is the one described in Sec.~\ref{sec:applications_reactors}.  We compute $\bar{g}$ in \equ{pairs} by averaging $|\mu|^2$ over random pairs of points inside the detector.

\section{Flavor and mass eigenstates}
\label{app:flavor}

Neutrinos are produced and detected as states of definite flavor.  Each flavor state is a combination of the three neutrino states of definite mass, called mass eigenstates.  Here, we show that this mixing changes the number of pairs of neutrinos that interfere only through the energy spectrum of the detected neutrinos.

\subsection{Neutrinos in different mass eigenstates}
\label{app:flavor_interference}

A detector identifies the flavor of a neutrino, $\alpha$, from the charged lepton that the neutrino produces when it interacts.  A neutrino that arrives in the mass eigenstate $\nu_i$ ($i = 1, 2, 3$) produces that lepton with an amplitude proportional to the element $U_{\alpha i}$ of the lepton mixing matrix.  The detection of a neutrino reveals its flavor in this way, but it does not reveal its mass.

We consider two neutrinos, $A$ and $B$, that arrive in different mass eigenstates, $\nu_i$ and $\nu_j$.  The amplitude for both of them to be detected with flavor $\alpha$, one at point 1 and the other at point 2, is
\begin{equation}
 \label{equ:amplitude_flavor}
 \Psi_\alpha(1,2) \propto U_{\alpha i}\, U_{\alpha j} \left[ \phi_A(1)\, \phi_B(2) - \phi_A(2)\, \phi_B(1) \right] \;,
\end{equation}
where $\phi_A$ and $\phi_B$ are the wave packets of the two neutrinos.  This amplitude has the same form as \equ{amplitude}.  Because neither detection reveals a mass, the detector cannot tell which of the two neutrinos was detected at which point, so the two paths interfere.  Thus, two neutrinos that are detected with the same flavor interfere even if they have different masses.

\subsection{Degree of coherence}
\label{app:flavor_coherence}

Each supernova neutrino reaches Earth in one of the three mass eigenstates, because the wave packets of different mass eigenstates separate from each other on the way~\cite{Dighe:1999bi, Kersten:2015kio}.  For the neutrinos that are detected with flavor $\alpha$, the two-point function of Appendix~\ref{app:derivation} is then
\begin{equation}
 \label{equ:twopoint_flavor}
 G_{\alpha\alpha}(x_1, x_2) = \sum_i |U_{\alpha i}|^2\, G_i(x_1, x_2) \;,
\end{equation}
where $G_i$ is the two-point function of the neutrinos that arrive in $\nu_i$.  Each $G_i$ contains the energy spectrum of those neutrinos and their momentum.

For a given energy, the momentum of a neutrino depends on its mass.  The momenta of two mass eigenstates differ by $\Delta m^2 c^3/(2E)$, where $\Delta m^2$ is the difference between their squared masses.  This difference changes the phase in \equ{coherence} by $\Delta m^2 c^4 \Delta z/(2 E \hbar c)$.  For the larger of the two measured values of $\Delta m^2$, $2.5 \times 10^{-3}$~eV$^2$~\cite{Esteban:2024eli}, the change is only 0.04~rad for neutrinos of 15~MeV detected 100~m apart.  We neglect this change.  Then, \equ{coherence} holds as written.  In it, $s(E)$ is the sum of the energy spectra of the three mass eigenstates, each weighted by $|U_{\alpha i}|^2$.  This sum is the energy spectrum of the neutrinos that are detected with flavor $\alpha$.

Reactor neutrinos, in contrast, travel too short a distance for the wave packets of their mass eigenstates to separate.  Each one is emitted in a state of definite flavor, which is a superposition of the three mass eigenstates, and remains in a superposition until it is detected.  On the way, only the relative phases of the superposition change.  The probability that the neutrino is detected with its original flavor, \ie, the survival probability of neutrino oscillations, depends on its energy and on the distance that it has traveled.  Equation~(\ref{equ:coherence}) holds also in this case.  In it, $s(E)$ is again the energy spectrum of the detected neutrinos, which is the emitted spectrum multiplied by the survival probability.

\subsection{Effect on our results}
\label{app:flavor_results}

Flavor mixing changes the number of pairs that interfere, \equ{pairs}, only through the rate of detected neutrinos, $\dd^2 N_{\rm det}/(\dd t\, \dd E)$.  Here, we state how each of our results accounts for the change of flavor.  For the Sun, we use the measured rates, which include this change.  For the reactor of Sec.~\ref{sec:applications_reactors}, the detector is 15~m from the core, whereas reactor neutrinos oscillate over kilometers, so their flavor does not change.  For the supernova, where the flavor changes inside the star, the energy spectrum of the detected $\bar{\nu}_e$ lies between that of the emitted $\bar{\nu}_e$ and that of the emitted $\bar{\nu}_\mu$ and $\bar{\nu}_\tau$.  Between these two cases, the number of pairs that interfere changes by a factor of 2--2.5, depending on the star (Sec.~\ref{sec:applications_supernova}).  For atmospheric neutrinos, we neglect oscillations, which overestimates the number of detected $\nu_\mu$ by a factor of 1.5 and the number of pairs that interfere by a factor of about three.  For the other sources, we use detection rates that were measured or projected.


%

\end{document}